\documentclass{article}

\usepackage{amsmath}
\usepackage{microtype}
\usepackage{graphicx}
\usepackage{subfigure}
\usepackage{booktabs} 
\usepackage{needspace}

\usepackage{hyperref}
\usepackage{xurl}

\usepackage[accepted]{mlsys2025}
\makeatletter
\renewcommand{\Notice@String}{Preprint, November 2026.}
\makeatother

\hypersetup{pdfsubject={Preprint}}

\mlsystitlerunning{BudgetSpec}

\begin{document}

\twocolumn[
\mlsystitle{Reducing Verification and Drafting Costs in Lossless Speculative Decoding}



\mlsyssetsymbol{equal}{*}

\begin{mlsysauthorlist}
\mlsysauthor{Haoxuan Luo}{uva}
\mlsysauthor{Jameson Sandler}{uva}
\mlsysauthor{Ferdinando Fioretto}{uva}
\end{mlsysauthorlist}

\mlsysaffiliation{uva}{University of Virginia, Charlottesville, VA, USA}

\mlsyscorrespondingauthor{Haoxuan Luo}{ayr7tb@virginia.edu}

\mlsyskeywords{Speculative decoding, LLM inference, CUDA Graphs, sparse drafting}

\vskip 0.3in

\begin{abstract}
In SGLang's DSpark implementation, the cost model used to select verification budgets misses CUDA Graph boundaries, while the drafter still computes full blocks even when only some positions are verified.
We introduce BudgetSpec, a DSpark-based system combining budget-aware sparse drafting, CUDA Graph-aware cost estimation, and position calibration. Sparse drafting uses the verification budget available before proposal sampling to select draft prefixes and performs packed vocabulary projection and draft-token sampling only for selected positions, preserving the target distribution.
Our cost model reduces held-out decode-time prediction mean absolute percentage error (MAPE) by 49\% relative to SGLang's additive model.
In Qwen3-8B serving on a single A100 GPU at concurrency 64, BudgetSpec improves end-to-end throughput by 6.07\% over the raw-confidence baseline and 7.90\% over our reproduction of DSpark's Sequential Temperature Scaling (STS) baseline. With other components fixed, graph-aware cost estimation improves throughput by 5.46\% over the additive model, while sparse drafting adds 1.62\% over fused dense drafting. Sparse drafting also improves throughput by 1.80\% on three additional workloads and 2.43\% on a long-output workload.
\end{abstract}

]
\printAffiliationsAndNotice{}

\section{Introduction}
\label{sec:intro}

Lossless speculative decoding accelerates language model inference by verifying multiple draft tokens in a single target model forward pass while preserving the target distribution~\cite{leviathan2023speculative,chen2023speculativesampling}. Early methods used autoregressive drafters. SpecDiff~\cite{christopher2025specdiff} uses discrete diffusion to generate draft tokens in parallel, while DFlash~\cite{chen2026dflash} generates an entire draft block in a single forward pass using a lightweight diffusion model. DSpark~\cite{cheng2026dspark} combines parallel drafting with a lightweight sequential module to introduce dependencies among draft tokens and improve their acceptance rates. In SGLang's asynchronous implementation, DSpark selects a global verification budget before sampling the current draft block, using historical acceptance estimates and predicted GPU execution costs.

\begin{figure}[t]
    \centering
    \includegraphics[width=0.99\columnwidth]{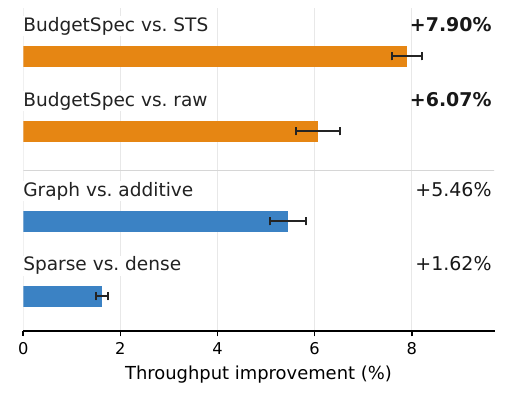}
    \caption{End-to-end throughput improvements at $C=64$. BudgetSpec uses position calibration, graph-aware cost estimation, and sparse drafting. The last two comparisons show component gains. Error bars show 95\% confidence intervals over eight paired runs.}
    \label{fig:main-serving-results}
\end{figure}

SGLang's additive cost model~\cite{sglang2026dspark} does not account for CUDA Graph boundaries when selecting the verification budget $K$. Verification batches are padded to captured graph sizes, so budgets that differ by only one verification row can have very different execution costs. In our experiments at concurrency $C=64$, for nearly full batches ($B\geq56$), scheduling with the additive model leaves an average of 27.99 padded CUDA Graph rows per decode step, compared with 0.015 under our graph-aware model.

The verification budget also limits how many draft positions can be used, but DSpark does not use it to reduce drafting. Its Markov-head drafter still performs vocabulary projection for all $D=7$ draft positions per request and samples the draft tokens sequentially. At $C=64$, 25\% of the positions computed with raw DSpark confidence and 41\% with position calibration are unused by verification or terminal correction in the current round (Figure~\ref{fig:draft-utilization}).

Skipping these positions is not as simple as stopping an autoregressive drafter. SpecDec++ and AdaEDL avoid additional draft-model forward passes by stopping early~\cite{huang2025specdecpp,agrawal2024adaedl}. In DSpark, the parallel backbone computes all draft hidden states in a single pass, so stopping Markov sampling after vocabulary projection does not save the projection cost. To save this work, positions must be selected before vocabulary projection, but the final verification widths are determined only after proposal sampling. The selection must also be independent of each position's own sampled token; otherwise, it can bias the proposal distribution seen by the verifier and invalidate the usual lossless correction. The global budget $K$ is already fixed before sampling and bounds how many draft positions can contribute to the current round. We use this budget together with historical confidence and current backbone hidden states to estimate which request prefixes to retain before proposal sampling.

\noindent\textbf{Contributions.}
We introduce \textbf{BudgetSpec}, a DSpark-based system that uses position-calibrated confidence and the verification budget for both scheduling and drafting. We make two changes:

\begin{itemize}
    \item \textbf{Graph-aware verification budgeting.}
    We extend SGLang's additive cost model with corrections for CUDA Graph padding and execution tiers. The model reduces held-out decode-time prediction MAPE from 4.11\% to 2.11\%, and improves throughput by 5.46\% at $C=64$ with position calibration and dense drafting fixed.

    \item \textbf{Budget-aware sparse drafting.}
    We use the verification budget, fixed before sampling, and a lightweight confidence estimator to select draft prefixes. We perform packed vocabulary projection and draft-token sampling only at the selected positions, using the matching sampling correction to preserve the target distribution. Sparse drafting reduces physical language model (LM) head projection rows per output token by 38.72\% and improves throughput by 1.62\% over fused dense drafting.
\end{itemize}

We evaluate BudgetSpec in SGLang using Qwen3-8B as the target model, the DSpark Qwen3-8B Markov drafter with $D=7$, and a single A100-80GB GPU. At $C=64$, BudgetSpec improves end-to-end throughput by 6.07\% over raw-confidence DSpark and 7.90\% over our reproduction of DSpark's Sequential Temperature Scaling (STS) baseline (Figure~\ref{fig:main-serving-results}). It also outperforms a vLLM-style profiled lookup baseline implemented in SGLang by 1.71\%. The graph-aware model improves throughput by 6.20\% at $C=32$ with position calibration and dense drafting fixed. Sparse drafting improves throughput by 1.80\% across three additional workloads and 2.43\% on a separate long-output workload.

\section{Background and Motivation}

\subsection{DSpark Speculative Decoding}
DSpark~\cite{cheng2026dspark} combines parallel drafting with a lightweight sequential head and adaptive verification. In the Markov-head variant used in our experiments, a DFlash-based backbone~\cite{chen2026dflash} takes an anchor token from the previous decoding round and masked tokens to compute hidden states for $D$ draft positions in parallel. An LM head projects these hidden states to vocabulary logits. A low-rank Markov head then adds a bias based on the previously sampled token and samples the draft tokens sequentially. This allows the draft tokens to depend on previous tokens within the block without requiring additional backbone forward passes.

DSpark also uses a confidence head to estimate the acceptance probability of each draft token. For request $r$ at position $j$, the predictor outputs $c_{r,j}$, which estimates the probability of acceptance given that all preceding draft tokens have been accepted. The confidence head uses the backbone hidden state and the previous-token Markov embedding. The probability that the first $j$ draft tokens are accepted is estimated by the prefix survival score $a_{r,j}=\prod_{i=1}^{j}c_{r,i}$. DSpark proposes Sequential Temperature Scaling (STS), which calibrates these cumulative probabilities from left to right. The position calibration used in BudgetSpec instead fits a separate temperature at each draft position by minimizing binary cross-entropy (BCE) on conditional acceptance estimates.

For a batch of $B$ active requests, DSpark selects a global verification budget $K$ for each decoding step, giving $M=B+K$ target verification rows, including one required row per request. The scheduler selects $K$ by maximizing estimated token progress per unit of execution time, using confidence estimates and a profiled GPU cost model. 
In SGLang's asynchronous implementation, the CPU selects $K$ before the current draft sampling, using per-request confidence estimates from two decoding steps earlier. After sampling, the GPU uses current confidence to rank candidate positions across requests and allocate a verification width $w_r$ to each request, selecting a prefix. For a width $w_r$, the target receives $w_r-1$ draft tokens as inputs. At the final target row, the sampler may test one additional proposal using the usual acceptance and residual correction, which we call terminal correction. The target verifies the selected prefixes, and the sampler applies the corresponding correction to preserve the target distribution.

\subsection{Related Work}
EAGLE uses target hidden states to improve draft quality, with later versions introducing dynamic draft trees~\cite{li2024eagle,li2024eagle2,li2025eagle3}. SpecDiff-2 improves the alignment between diffusion drafters and target models~\cite{sandler2026specdiff2}, while DFlare uses richer target features to improve draft quality~\cite{zhang2026dflare}. Domino introduces a lightweight causal head to model dependencies between draft positions without sequential backbone execution~\cite{huang2026domino}.

Predicted acceptance probabilities can be used to adjust draft and verification lengths. SpecDec++ trains an acceptance prediction head and stops autoregressive drafting when the predicted probability that at least one draft token will be rejected exceeds a threshold~\cite{huang2025specdecpp}. AdaEDL uses the entropy of draft logits to estimate a lower bound on token acceptance probability and stop drafting early~\cite{agrawal2024adaedl}. AdaFlash uses an adaptive length head to select how many tokens from a diffusion draft to verify~\cite{qian2026adaflash}. vLLM uses a lightweight logistic model to estimate acceptance probabilities from draft logits for drafters without a confidence head. The model is updated online using target verification outcomes~\cite{delfin2026onlineestimator}. We design more accurate, low-overhead acceptance predictors for DSpark and evaluate how their estimates affect verification scheduling.

Hardware-aware scheduling has also been studied extensively. Sequoia optimizes speculative trees based on model and hardware costs~\cite{chen2024sequoia}, while BASTION constructs verification trees from DFlash predictions using path confidence and a calibrated latency model~\cite{oh2026bastion}. D-cut allocates verification budgets across requests based on acceptance estimates and runtime costs~\cite{liu2026dcut}. DScale improves verification efficiency through adaptive verification lengths, attention tiles, and CUDA Graph execution, while retaining full-length drafting~\cite{chen2026dscale}. The vLLM implementation of DSpark also accounts for CUDA Graph execution using profiled lookup tables~\cite{vllm2026adaptiveverification}. Our model instead adds fitted correction terms to SGLang's additive cost model to capture the effects of CUDA Graph tiers and their boundaries. We further use the selected verification budget to reduce draft computation, rather than only controlling target verification.

Other methods reduce the cost of draft generation. MagicDec uses a sparse KV cache for drafting~\cite{sadhukhan2025magicdec}, and SpecGen uses sparse attention for self-speculative decoding~\cite{zhao2026sparsespec}. FR-Spec and VocabTrim reduce LM-head computation by restricting the draft vocabulary using token frequency~\cite{zhao2025frspec,goel2025vocabtrim}. DynaSpec and NanoSpec use context-dependent vocabulary selection to further reduce the active vocabulary during drafting~\cite{zhang2026dynaspec,chen2026nanospec}. These methods reduce the vocabulary size used in projection, while our sparse drafting reduces the number of positions requiring projection. We retain the full vocabulary at the selected positions.

\subsection{Motivating Measurements}
\label{sec:motivation}

Verification cost depends on the captured CUDA Graph size, not just the requested number of verification rows. When the requested size crosses a graph boundary, execution time can increase sharply because the batch is padded to a larger graph. In separate instrumented runs at $C=64$, SGLang's additive cost model leaves an average of 27.99 padded CUDA Graph rows per step when the batch is nearly full ($B\geq56$). This suggests that verification budgets should account for the actual graph execution size.

\begin{figure}[t]
    \centering
    \includegraphics[width=\columnwidth]{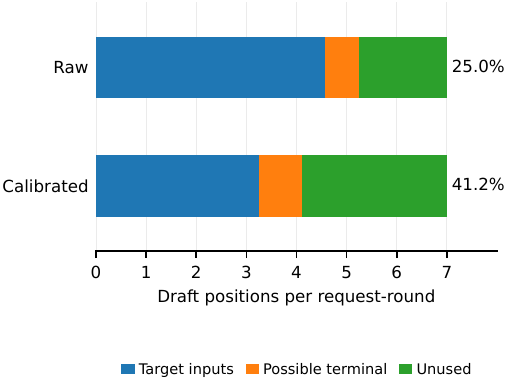}
    \caption{Mean draft-position use per active request and decoding round at $C=64$ with raw and position-calibrated DSpark confidence. Both configurations compute seven draft positions per round. Percentages indicate positions outside the range used for verification or terminal correction.}
    \label{fig:draft-utilization}
\end{figure}

The verification budget also limits which draft positions can be used, but DSpark's dense drafter still computes all $D=7$ positions. Figure~\ref{fig:draft-utilization} compares the raw DSpark confidence head (without temperature scaling) with its position-calibrated version under the same graph-aware cost model at $C=64$. The mean number of draft-token inputs per request is 4.575 with raw confidence and 3.257 with position calibration. Even after accounting for the additional proposal potentially used for terminal correction, 25\% and 41\% of computed draft positions are unused, respectively. In these measurements, position calibration selects shorter verification widths, leaving more draft positions unused.

These positions represent unnecessary drafting computation in the current round, but they cannot simply be skipped in advance because the final verification widths depend on confidence estimates obtained during Markov sampling. In separate component measurements at $C=64$, vocabulary projection and sequential Markov sampling take median times of 2.31 ms and 1.61 ms, respectively, when $B\geq56$. Reducing work in these two operations offers an opportunity to improve serving throughput without changing the parallel backbone.

\section{System Design}

\begin{figure*}[t]
    \centering
    \includegraphics[width=\textwidth]{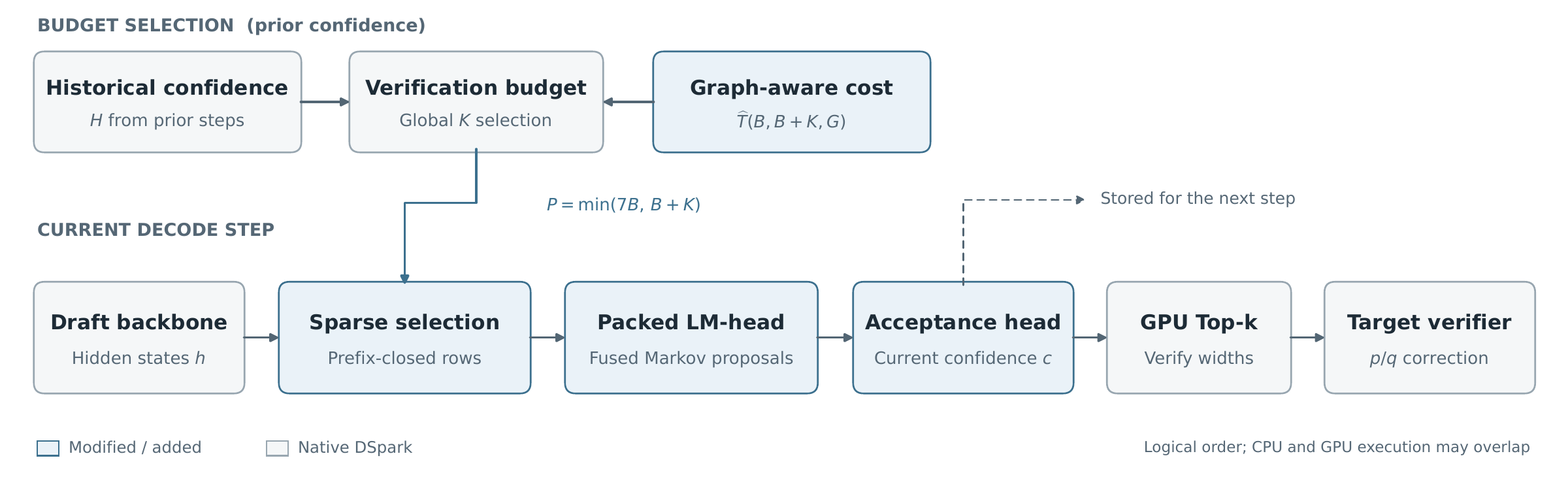}
    \caption{Overview of BudgetSpec. Historical confidence and the estimated GPU cost determine the global verification budget before current draft sampling. This budget also guides sparse draft projection.}
    \label{fig:system-overview}
\end{figure*}

Figure~\ref{fig:system-overview} summarizes a BudgetSpec decoding step. The CPU selects the verification budget $K$ using historical confidence and the graph-aware cost estimate before current proposal sampling. After the drafter backbone computes hidden states, BudgetSpec selects draft prefixes for packed vocabulary projection and Markov sampling. Then current confidence determines the per-request verification widths for target verification.

\subsection{Acceptance Prediction and Calibration}
\label{sec:acceptance-prediction}

DSpark uses a linear confidence head to estimate the conditional acceptance probability of each draft token~\cite{cheng2026dspark}. The head takes the drafter's hidden state and the previous-token Markov embedding as input. BudgetSpec retains this head and applies position calibration. Following temperature scaling, we fit a separate scalar temperature $T_j$ for each draft position by minimizing the BCE of conditional acceptance estimates on calibration data. During inference, we divide the confidence head's logit by $T_j$ before applying the sigmoid. The temperatures are learned offline and remain fixed during serving. Calibration requires only a scalar operation per prediction, without additional feature extraction or model inference.

We also evaluate compact MLP predictors as alternatives to the calibrated head, studying whether more accurate acceptance estimates improve verification scheduling. Our MLP predictors use a reduced input representation. Instead of using the full 4,352-dimensional hidden state and Markov embedding, we rank the input coordinates by $|w_i|\sigma_i$, where $w_i$ is the corresponding weight of the original DSpark confidence head and $\sigma_i$ is the standard deviation of that coordinate in the training data. We retain the top 1,024 coordinates, consisting of 812 hidden-state and 212 Markov-embedding coordinates. The MLP has one hidden layer with 16 units and SiLU activation, followed by a sigmoid output.

We evaluate three variants, MLP-0, MLP-3, and MLP-8, with zero, three, and eight additional scalar features, respectively. MLP-3 uses post-Markov proposal concentration $\sum_{v\in V}q_{r,j}(v)^2$, the previous sampled token's probability, and the maximum absolute value of the drafter's final residual stream before RMS normalization. MLP-8 uses a different set of eight scalar features. All three variants share the same 1,024 selected coordinates. Additional features are normalized using training statistics, with missing-value indicators where needed. We also evaluate a separate predictor using 71 engineered input signals. Most of its additional runtime comes from signal extraction in our implementation.

We train the MLP predictors using the conditional acceptance probability $y_{r,j}=\sum_{v \in V}\min\{p_{r,j}(v),q_{r,j}(v)\}$, where $p_{r,j}$ and $q_{r,j}$ are the target and post-Markov proposal distributions, respectively. This provides the expected acceptance probability rather than a binary outcome from one sampled proposal. We minimize BCE loss against these targets. Each predictor replaces the original confidence head without changing DSpark's verification scheduler.

\subsection{Graph-Aware Verification Cost Model}

The original DSpark estimates GPU execution cost using a lookup table of profiled steps-per-second (SPS) values~\cite{cheng2026dspark}. The SGLang implementation uses an additive cost model~\cite{sglang2026dspark}:
\begin{equation}
    \widehat{T}_{\mathrm{Add}}(B,M)
    = c + \alpha(B) + \theta(M),
\end{equation}
where $B$ is the number of active requests, $M=B+K$ is the requested number of verification rows, and $K$ is the additional verification budget. The functions $\alpha$ and $\theta$ are interpolated cost profiles for the number of active requests and verification rows, respectively.

The additive model does not explicitly account for CUDA Graph execution tiers. Verification batches are padded to the smallest available captured graph size $G\geq M$, so execution time can change sharply when $M$ crosses a graph boundary. A simple correction is to replace $M$ with $G$ in the additive model. This accounts for graph padding, but does not explicitly model changes across graph tiers or the request-slot capacity of a captured graph.

We extend the additive model with a correction for these effects:
\begin{equation}
\begin{aligned}
    \widehat{T}_{\mathrm{Graph}}(B,M,G;C_{\mathrm{cap}})
    ={}& \widehat{T}_{\mathrm{Add}}(B,M) \\
    &+ \Delta_{\mathrm{graph}},
\end{aligned}
\end{equation}
where $C_{\mathrm{cap}}$ is the maximum number of request slots supported by the captured graph, distinct from its verification-row capacity $G$. The correction is
\begin{equation}
\begin{aligned}
    \Delta_{\mathrm{graph}} = \rho(B)\bigg[
    &\beta_0 + \beta_1\frac{B}{128}
    + \beta_2\big(\theta(G)-\theta(M)\big) \\
    &+ \sum_{g\in\{128,256,512\}}
    \gamma_g \mathbf{1}\{G>g\} \\
    &+ \beta_3\frac{\min(G,C_{\mathrm{cap}})-B}{128}
    \bigg],
\end{aligned}
\end{equation}
where $\rho(B)$ is a clipped linear ramp from zero at $B\leq16$ to one at $B\geq24$, retaining the additive estimate at low occupancy outside the profiling support.

The term $\theta(G)-\theta(M)$ accounts for the additional cost of graph padding. 
The indicator terms capture cost changes at the preselected graph-size thresholds of 128, 256, and 512 rows. The final term accounts for unused request slots in the captured graph, while the constant and $B/128$ terms adjust the baseline cost. We fit the seven coefficients using constrained least squares on 56 profiling configurations at $B\in\{24,32,64,96,128\}$, weighting each batch-size group equally. The fit constrains $\beta_2\in[0,1]$, $\gamma_g\geq0$, and $\beta_3\geq0$.

We retain DSpark's verification budget optimizer and GPU allocation strategy. The cost model changes the estimate used to select $K$, while the GPU allocator still uses current confidence to determine per-request verification widths.

\subsection{Budget-Aware Sparse Drafting}

\begin{figure}[t]
    \centering
    \includegraphics[width=\columnwidth]{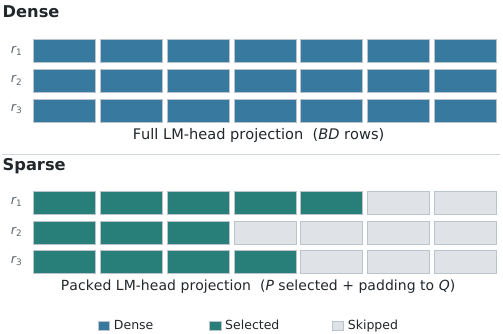}
    \caption{Dense and sparse LM-head projection. Dense drafting projects all $BD$ positions, while sparse drafting selects $P$ positions and pads to $Q$ rows. The prefix masks are illustrative.}
    \label{fig:sparse-execution}
\end{figure}

DSpark projects the hidden states of all draft positions through the LM head, even though adaptive verification may use only a subset of the resulting tokens. We use the global verification budget $K$, determined before the current proposals are sampled, to select a draft prefix for each request. We retain the full parallel backbone but perform vocabulary projection and draft-token sampling only at the selected positions (Figure~\ref{fig:sparse-execution}).

For $B$ active requests with maximum draft length $D$, we set the selection budget to
\begin{equation}
    P = \min(BD, B+K).
\end{equation}
The verifier uses at most $K$ draft tokens as inputs, while terminal correction may use one additional proposal per request. So at most $B+K$ draft positions can contribute to the current round. We use this bound as the selection capacity. However, the budget does not determine how these positions should be distributed across requests, since the final verification widths depend on current confidence. The host determines $P$ before proposal sampling, and the GPU selects the positions after the backbone hidden states become available.

The original DSpark confidence head cannot directly provide all the estimates needed for this selection. At position $j>1$, its confidence depends on the preceding token $x_{j-1}$, which has not yet been sampled. So we use a separate ridge regression model to estimate conditional confidence before proposal sampling. This estimator is used only for draft-position selection, not for verification scheduling. The model uses 30 input features and an intercept to predict the logit of position-calibrated DSpark confidence. Its inputs include historical confidence, request and batch information, an affine score from the current backbone hidden states, and draft-position indicators.

For each position, we apply the sigmoid to obtain an estimated confidence $\hat{c}_{r,j}$ and compute its prefix score $\hat{a}_{r,j}=\prod_{i=1}^{j}\hat{c}_{r,i}$. We select the $P$ positions with the highest prefix scores, breaking ties in favor of earlier positions. Since these scores are nonincreasing with draft depth, the selected positions form a prefix for each request. Each request $r$ then has a selected draft length $L_r\in\{0,\ldots,D\}$, with $\sum_r L_r=P$ when sparse execution is enabled. This allows longer prefixes for requests with higher estimated acceptance, while ensuring that preceding tokens needed for Markov sampling are retained.

We pack the selected hidden states and perform vocabulary projection on the packed rows, with padding to a supported CUDA Graph size. Our fused Markov sampler processes the packed logits directly, without reconstructing the full dense logits tensor.

For retained positions, draft tokens are sampled from the original conditional Markov distribution $q$. If verification reaches the first omitted position, the sampler uses the auxiliary proposal distribution $\delta_0(v)=\mathbf{1}\{v=0\}$ with the corresponding acceptance and residual correction. The choice of token 0 is arbitrary; the matching correction preserves the target distribution. We restrict each request's verification width to $1\leq w_r\leq L_r+1$, including one required target row.

\section{Losslessness and Implementation}

Selecting draft tokens based on their sampled values can change the proposal distribution seen by the verifier~\cite{cheng2026dspark}. For example, suppose $q(a)=q(b)=0.5$, but a selection policy retains token $a$ with probability $0.8$ and token $b$ with probability $0.2$. Among the selected tokens, the distribution becomes $q'(a)=0.8$ and $q'(b)=0.2$, rather than the original $q$. If the verifier still uses the original $q$ for acceptance and residual correction, the output distribution may no longer match the target distribution $p$. Our method avoids this issue by determining the draft lengths before the current proposals are sampled. The retained positions form a prefix for each request, and their tokens are sampled from the original conditional Markov distribution.

\noindent\textbf{Proposition 1 (Losslessness).}
Suppose the sparse draft lengths are determined before the current proposal sampling, and the decision to verify each position depends only on information available before sampling its proposal. Assume that the verifier uses the correct conditional target and proposal distributions with matching acceptance, residual, and terminal correction. Then sparse drafting preserves the target model's autoregressive output distribution under the same EOS and output-length stopping rules.

\noindent\textit{Proof sketch.}
Fix a request $r$ and a retained draft position $j$. Let $\mathcal{H}_{r,j}$ denote the information available before sampling its proposal $X_{r,j}$, including the current batch state, and let $I_{r,j}=1$ if this proposal is selected for verification. The sparse draft lengths and global budget $K$ are determined before the current proposals are sampled. The confidence $c_{r,j}$ depends on the backbone hidden state and the preceding token $X_{r,j-1}$, but not $X_{r,j}$. The prefix scores satisfy $a_{r,j+1}\leq a_{r,j}$, with ties broken in favor of earlier positions. Although $X_{r,j}$ may affect the scores of later positions, these positions cannot displace position $j$ in DSpark's top-$K$ allocation. Other requests' scores can also affect the allocation, but their proposal samples are independent of $X_{r,j}$ conditional on the batch state. Thus, whether position $j$ is selected does not depend on its own sampled value, giving
\begin{equation}
    \Pr(X_{r,j}=v\mid\mathcal{H}_{r,j},I_{r,j}=1)
    =q_{r,j}(v\mid\mathcal{H}_{r,j}).
\end{equation}

For a selected proposal, let $p_j$ and $q_j$ denote the target and proposal distributions conditioned on the current accepted prefix. A proposal $x\sim q_j$ is accepted with probability $\min\{1,p_j(x)/q_j(x)\}$. On rejection, the sampler draws from the normalized positive part of $p_j-q_j$. The resulting token therefore follows the target distribution:
\begin{equation}
\begin{aligned}
    \Pr(Y_j=v)
    &= \min\{p_j(v),q_j(v)\} \\
    &\quad + [p_j(v)-q_j(v)]_+ = p_j(v).
\end{aligned}
\end{equation}
At the terminal position, the same correction applies using either a retained Markov proposal or the auxiliary distribution $\delta_0$ at the first omitted position. Using $\delta_0$ with the matching correction is equivalent in distribution to sampling the terminal token directly from $p_j$. If all $D$ proposals are accepted, the bonus token is sampled directly from $p_j$. Applying this argument over successive tokens and decoding rounds completes the proof.

\paragraph{Runtime Implementation.}
We implement sparse drafting in SGLang's DSpark implementation. The GPU selects the positions and performs packed vocabulary projection without sending the selection results back to the CPU. For a draft CUDA Graph supporting $B_{\mathrm{cap}}$ request slots, we use $Q=\min(DB_{\mathrm{cap}},32\lceil P/32\rceil)$ projection rows, subject to supported CUDA Graph sizes. Rounding to multiples of 32 limits the number of CUDA Graph sizes that must be captured, but introduces some padding overhead. We estimate the projection-path savings using a fitted cost model based on measured GPU operation times. We enable sparse execution only when the predicted savings exceed 0.5 ms and a supported sparse graph is available; otherwise, we use the original fused dense path. The threshold was selected on development workloads to avoid slowdowns when the batch becomes small.

We compute conditional confidence through position $\min(L_r+1,D)$ and use ridge estimates for missing confidence values at later positions when updating historical confidence. These estimates affect future verification scheduling but do not change the proposal distributions or the acceptance and residual correction used by the verifier. We maintain per-request state as requests enter and leave the batch, ensuring that reused slots do not carry state from previous requests.
We tested sampling and terminal correction on 24 small synthetic distributions using 65,536 samples per case, and all tests passed the statistical checks.

\section{Evaluation}
\subsection{Experiment Setup}

We evaluate our methods using the DSpark implementation in SGLang~\cite{zheng2024sglang,cheng2026dspark}. We use Qwen3-8B~\cite{yang2025qwen3} as the target model and the publicly released DSpark Qwen3-8B Markov-head drafter. We use its pretrained block size of $D=7$ in all configurations. All experiments run on a single NVIDIA A100-SXM4-80GB GPU with BF16 precision and tensor parallelism of one. Both the target and drafter use SGLang's \texttt{fa3} attention backend with its SM80-compatible \texttt{sgl-kernel} implementation. Our implementation is based on SGLang commit \texttt{94602c9}, with fused Markov sampling backports and BudgetSpec modifications. We use temperature 1, top-$p$ of 1, and unrestricted top-$k$ sampling. We use Qwen3's nonthinking mode for all serving workloads. For the main serving experiments, the maximum context length is 4096 tokens, and outputs are capped at 256 tokens. Our serving workloads use prompts from Open PerfectBlend~\cite{labonne2024openperfectblend}, covering general instructions, mathematical reasoning, code generation, and long contexts. The main comparison uses two disjoint workloads of 1,024 requests each, with 256 requests from each category. We evaluate eight configurations at concurrency $C=64$, running each configuration four times on each workload. We also compare the additive and graph-aware cost models at $C=32$, with position calibration and dense drafting fixed, using two paired runs on each of the same workloads. All 1,024 requests are submitted together, so request completion time includes queueing. 
We also evaluate sparse drafting on three additional 1,024-request workloads from Open PerfectBlend, each containing 256 prompts from the same four categories. A separate long-output workload contains 256 requests, with 64 from each category and an output cap of 1,024 tokens. These experiments use $C=64$ and the same sampling settings as the main evaluation.

We compare different acceptance predictors, verification cost models, and dense or sparse drafting. Position calibration uses 60 calibration prompts. The MLP predictors use 300 training and 60 development prompts, while the ridge selector uses 384 training and 128 development prompts. The held-out predictor evaluation excludes predictor training, calibration, and development prompts. Serving workloads are also screened against predictor and ridge development data at the prompt level.
Prediction accuracy is evaluated using BCE on 288 held-out prompts from TheoremQA~\cite{chen-etal-2023-theoremqa}, BBH~\cite{suzgun-etal-2023-challenging}, and WildBench~\cite{lin2025wildbench}, with 96 prompts from each dataset. We evaluate decode-time prediction using MAPE on 36 held-out profiling configurations. Serving throughput is measured as the number of returned output tokens divided by total workload execution time, including prefill and decoding. Server startup and warmup are excluded. We report geometric mean throughput improvements from paired runs, with 95\% confidence intervals computed from paired log-throughput ratios. We measure verification decisions and GPU execution time in separate runs.

\subsection{End-to-End Serving Performance}
\label{sec:end-to-end-serving}

Table~\ref{tab:unified-serving} compares eight configurations at $C=64$, with different acceptance predictors, cost models, and drafting methods. Configuration A uses the original DSpark confidence head without calibration, SGLang's additive cost model, and fused dense drafting. B uses our reproduction of DSpark's Sequential Temperature Scaling (STS). C combines STS with our graph-aware cost model, while D uses position calibration with the additive model. E uses a vLLM-style profiled lookup implemented in SGLang. F combines position calibration and our graph-aware cost model with dense drafting. G replaces F's predictor with MLP-3, while BudgetSpec (H) replaces dense drafting with budget-aware sparse drafting.

\begin{table}[t]
    \centering
    \caption{End-to-end throughput at $C=64$. TPS denotes output tokens per second, reported as the geometric mean over eight runs. Pos. denotes position calibration; Add. is SGLang's additive cost model; Graph is our graph-aware model; Lookup is a vLLM-style profiled lookup implemented in SGLang. H denotes BudgetSpec.}
    \label{tab:unified-serving}
    \small
    \setlength{\tabcolsep}{3.3pt}
    \begin{tabular}{llllr}
        \toprule
        Config. & Predictor & Cost & Draft & TPS \\
        \midrule
        A & Raw   & Add.   & Dense  & 3435.3 \\
        B & STS   & Add.   & Dense  & 3377.0 \\
        C & STS   & Graph  & Dense  & 3537.5 \\
        D & Pos.  & Add.   & Dense  & 3400.1 \\
        E & Pos.  & Lookup & Dense  & 3582.7 \\
        F & Pos.  & Graph  & Dense  & 3585.7 \\
        G & MLP-3 & Graph  & Dense  & 3602.4 \\
        \textbf{H} & \textbf{Pos.} & \textbf{Graph} & \textbf{Sparse} & \textbf{3643.8} \\
        \bottomrule
    \end{tabular}
\end{table}

\noindent\textbf{BudgetSpec achieves the highest throughput among all eight configurations at $C=64$.}
It reaches 3643.8 output tokens/s, improving throughput by 7.90\% (95\% CI: 7.59--8.21\%) over the reproduced DSpark STS baseline B and by 6.07\% (95\% CI: 5.62--6.52\%) over the raw-confidence baseline A. BudgetSpec also outperforms the vLLM-style profiled-lookup configuration (E) by 1.71\% (95\% CI: 1.48--1.94\%) and the fastest dense configuration (G) by 1.15\% (95\% CI: 0.95--1.35\%). All four gains are positive in all eight paired runs.

Figure~\ref{fig:main-serving-results} shows the overall gains and the contributions of our two main system improvements. With position calibration and dense drafting fixed, our graph-aware cost model improves throughput by 5.46\% (95\% CI: 5.08--5.83\%) over SGLang's additive model (F versus D). Sparse drafting adds another 1.62\% (95\% CI: 1.50--1.75\%) with the same predictor and graph-aware cost model (H versus F). The profiled lookup also accounts for CUDA Graph execution and achieves similar throughput to our graph-aware model under dense drafting (E versus F). BudgetSpec improves further by reducing draft computation.

Under our bulk-arrival workload, the throughput gains also reduce request completion latency. BudgetSpec reduces the 95th-percentile completion latency by 7.59\% compared with B and 1.77\% compared with F. Table~\ref{tab:category-latency} shows improvements across all four workload categories. Mean completion latency decreases by 1.65--1.73\% compared with F and by 7.16--7.47\% compared with B. The 95th-percentile completion latency also decreases by 1.70--1.96\% compared with F. These improvements are observed across general instructions, mathematical reasoning, code generation, and long-context requests.

\begin{table}[t]
    \centering
    \caption{Mean request completion latency by category at $C=64$. H is BudgetSpec, F uses the same predictor and cost model with dense drafting, and B uses STS with the additive cost model. Negative values indicate lower latency.}
    \label{tab:category-latency}
    \small
    \setlength{\tabcolsep}{4pt}
    \begin{tabular}{lrrr}
        \toprule
        Category & H (s) & vs. F (\%) & vs. B (\%) \\
        \midrule
        General      & 34.97 & $-1.65$ & $-7.32$ \\
        Math         & 34.08 & $-1.68$ & $-7.47$ \\
        Code         & 35.34 & $-1.70$ & $-7.16$ \\
        Long-context & 36.19 & $-1.73$ & $-7.39$ \\
        \bottomrule
    \end{tabular}
\end{table}

\subsection{Acceptance Prediction Analysis}

We evaluate acceptance prediction using BCE on 288 held-out prompts, covering 39,226 labeled draft positions. Table~\ref{tab:predictor} compares prediction accuracy and additional runtime at batch size 64. Position calibration reduces the original DSpark confidence head's BCE from 0.4977 to 0.4589, with negligible additional runtime and no new predictor model.

\begin{table}[t]
    \centering
    \caption{Acceptance prediction BCE on 288 held-out prompts and additional predictor runtime at batch size 64. BCE is averaged over three seeds; runtime is measured separately and includes feature extraction, predictor inference, and host transfer.}
    \label{tab:predictor}
    \small
    \begin{tabular}{lcc}
        \toprule
        Predictor & BCE & Extra time (ms) \\
        \midrule
        DSpark (raw) & 0.4977 & 0 \\
        DSpark (position-calibrated) & 0.4589 & $\approx 0$ \\
        MLP-0 & 0.4508 & $\approx 0$ \\
        MLP-3 & 0.4070 & 0.134 \\
        MLP-8 & 0.4031 & 0.365 \\
        71-feature predictor & 0.4028 & 28.415 \\
        \bottomrule
    \end{tabular}
\end{table}

\Needspace{4\baselineskip}
\noindent\textbf{Position calibration improves confidence estimates with negligible overhead, while MLP-3 achieves higher accuracy at a small additional cost.}
MLP-0 achieves a BCE of 0.4508 using only the selected input coordinates. Adding three scalar features in MLP-3 reduces BCE to 0.4070, an 11.3\% improvement over position calibration and an 18.2\% improvement over the uncalibrated DSpark confidence head. MLP-8 and the 71-feature predictor achieve slightly lower BCE values of 0.4031 and 0.4028, but add 0.365 and 28.415 ms of runtime, respectively. MLP-3 adds only 0.134 ms and retains most of the prediction improvement at much lower cost.

Better prediction accuracy does not necessarily lead to equally large serving gains. With the graph-aware cost model and dense drafting fixed, MLP-3 improves throughput by 0.46\% (95\% CI: 0.22--0.71\%) over position calibration (G versus F). The gain is positive in all eight paired runs. The mean selected verification widths are similar, 4.274 for MLP-3 and 4.268 for position calibration, but MLP-3 uses 1.44\% fewer target CUDA Graph rows per output token and returns 0.84\% more tokens per decode step. With position calibration, the graph-aware scheduler already selects $M=256$ in 94.67\% of nearly full decode steps, which may limit the effect of further predictor improvements on the global verification budget. These results show that the learned predictor improves verification scheduling, although its end-to-end throughput gain is much smaller than its BCE improvement. BudgetSpec uses position calibration, which also provides the training targets for its sparse selector.

\subsection{Graph-Aware Cost Evaluation}

We evaluate decode-step cost prediction on 36 held-out profiling configurations at $B\in\{40,80,112\}$, which were not used to fit the graph correction. We measure the elapsed time between consecutive decode-step timestamps recorded by SGLang, rather than the time spent in target verification alone. Table~\ref{tab:cost-model} compares our graph-aware cost model with DSpark's original SPS model, SGLang's additive model, and a simple baseline that replaces $M$ with the captured CUDA Graph size $G$ in the additive model.

Replacing $M$ with $G$ reduces MAPE from 4.11\% to 3.57\%. Our fitted correction further reduces MAPE to 2.11\%, a 49\% reduction relative to the additive model and a 41\% reduction relative to graph-size rounding. Since the scheduler compares estimated costs across verification budgets, we also evaluate cost ratios across 102 pairs of configurations from the same profiling groups. Ratio absolute percentage error (APE) measures the error in predicting the ratio of decode times between two configurations. Our model reduces ratio APE from 3.93\% to 2.04\%, compared with 1.99\% for graph-size rounding.

\begin{figure*}[t]
    \centering
    \subfigure[$B=80$]{
        \includegraphics[width=0.48\textwidth]{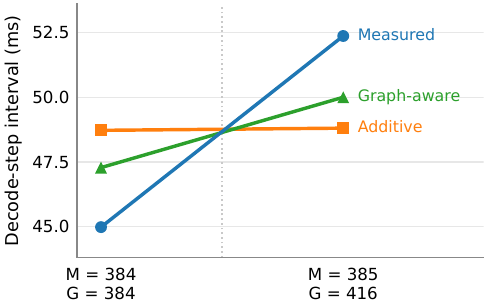}
        \label{fig:graph-cost-b80}
    }
    \hfill
    \subfigure[$B=112$]{
        \includegraphics[width=0.48\textwidth]{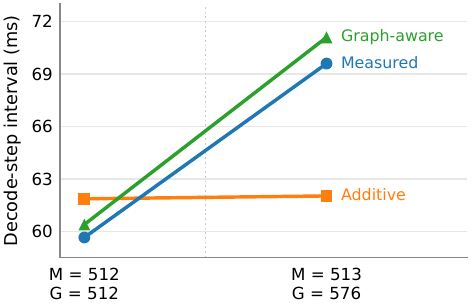}
        \label{fig:graph-cost-b112}
    }
    \caption{Measured and predicted decode-step intervals near CUDA Graph boundaries at $B=80$ and $B=112$, with $C_{\mathrm{cap}}=B$. Each measured point is the median of three independent run medians.}
    \label{fig:graph-cost}
\end{figure*}

Figure~\ref{fig:graph-cost} compares measured and predicted costs near two CUDA Graph boundaries. At $B=112$, increasing $M$ from 512 to 513 raises the measured decode-step interval by 16.65\%, while the additive model predicts only a 0.27\% increase. Our graph-aware model captures this sharp increase. At $B=80$, it also improves on the additive model, although it underestimates the size of the increase.

\begin{table}[t]
    \centering
    \caption{Decode-step cost prediction errors: MAPE on 36 held-out configurations and ratio APE on 102 within-group pairs.}
    \label{tab:cost-model}
    \small
    \begin{tabular}{lcc}
        \toprule
        Cost Model & MAPE (\%) &
        Ratio APE (\%) \\
        \midrule
        DSpark SPS & 18.79 & 9.43 \\
        SGLang Additive & 4.11 & 3.93 \\
        Graph-size rounding & 3.57 & \textbf{1.99} \\
        \textbf{Graph-aware (Ours)} & \textbf{2.11} & 2.04 \\
        \bottomrule
    \end{tabular}
\end{table}

\noindent\textbf{Graph-aware cost estimation improves serving throughput at both $C=32$ and $C=64$.}
With position-calibrated confidence and dense drafting fixed, our model improves throughput over SGLang's additive model by 6.20\% (95\% CI: 5.69--6.71\%) at $C=32$ and 5.46\% (95\% CI: 5.08--5.83\%) at $C=64$. The gain at $C=32$ is positive in all four paired runs. At $C=64$, our model also improves throughput by 4.75\% (95\% CI: 4.45--5.05\%) with reproduced STS confidence. These gains require no changes to DSpark's verification budget optimizer or GPU allocator.

The improvement is reflected in how verification budgets are selected. At $C=64$ with $B\geq56$, the graph-aware model selects $M=256$ in 94.67\% of decode steps, compared with 42.43\% for the additive model. This nearly eliminates CUDA Graph padding in these steps, reducing the mean number of padded rows per step from 27.99 to 0.015. In separate instrumented runs with position calibration, our model uses 10.30\% fewer target CUDA Graph rows per output token at $C=64$ and 14.30\% fewer at $C=32$. At $C=32$, the mean decode-step time decreases by 14.90\%, while the number of decode tokens generated per step decreases by 9.39\%. The reduction in step time more than offsets the lower token progress per step, resulting in higher end-to-end throughput.

\subsection{Sparse Drafting Analysis}
\label{sec:sparse-analysis}

We compare sparse drafting with SGLang's fused dense Markov implementation, using the same position-calibrated DSpark confidence predictor and graph-aware cost model. At $C=64$, sparse drafting improves end-to-end throughput by 1.62\% (95\% CI: 1.50--1.75\%) across eight paired runs. An independent evaluation on three disjoint workloads of 1,024 requests each shows a 1.80\% improvement (95\% CI: 1.65--1.95\%) across 12 paired runs, all with positive gains. On a separate long-output workload with a 1,024-token output cap, sparse drafting improves throughput by 2.43\% (95\% CI: 1.48--3.40\%) across six paired runs.

\noindent\textbf{Sparse drafting improves throughput by reducing computation in vocabulary projection and draft-token sampling.}
Table~\ref{tab:sparse-mechanism} compares GPU execution and token progress in the $C=64$ instrumented runs. Sparse drafting reduces physical LM-head projection rows per output token by 38.72\%, from 2.068 to 1.267. For nearly full batches ($B\geq56$), the mean decode-step time decreases by 1.83\%. Across all decode steps, tokens per step decrease by only 0.55\%, while target CUDA Graph rows per output token increase slightly by 0.17\%. Sparse drafting therefore saves execution time with little loss in token progress, without reducing target verification work.

\begin{table}[t]
    \centering
    \caption{GPU execution and token progress at $C=64$. Decode-step times use $B\geq56$; other metrics include all decode steps. Measurements are from instrumented serving runs.}
    \label{tab:sparse-mechanism}
    \small
    \setlength{\tabcolsep}{3pt}
    \begin{tabular}{lrrr}
        \toprule
        Metric & Dense F & Sparse H & Change \\
        \midrule
        LM-head rows/token & 2.068 & 1.267 & $\mathbf{-38.72\%}$ \\
        Step time (ms) & 39.490 & 38.766 & $-1.83\%$ \\
        Tokens/step & 204.025 & 202.902 & $-0.55\%$ \\
        Target graph rows/token & 1.230 & 1.232 & $+0.17\%$ \\
        \bottomrule
    \end{tabular}
\end{table}

\begin{table}[t]
    \centering
    \caption{Decode-step times from separate implementation ablations at $C=64$ with $B\geq56$. All implementations use the same acceptance predictor and graph-aware cost model.}
    \label{tab:sparse-ablation}
    \small
    \begin{tabular}{p{0.70\columnwidth}r}
        \toprule
        Implementation & Step time (ms) \\
        \midrule
        Fused dense (SGLang) & 40.451 \\
        Sparse selection, dense computation & 40.865 \\
        Sparse projection with dense-logit reconstruction & 40.006 \\
        \textbf{Ours (direct packed sampling)} & \textbf{39.511} \\
        \bottomrule
    \end{tabular}
\end{table}

Reducing the number of selected positions alone is not enough to save execution time. Table~\ref{tab:sparse-ablation} compares different implementations when the batch is nearly full ($B\geq56$) at $C=64$. Applying sparse position selection while retaining dense computation increases the step time by 0.414 ms, from 40.451 to 40.865 ms. Sparse projection with dense-logit reconstruction reduces it to 40.006 ms. Our implementation samples directly from the packed logits, reducing the step time to 39.511 ms. This saves 0.940 ms per step compared with the original fused dense implementation and 0.495 ms compared with sparse projection followed by dense-logit reconstruction. Both sparse projection and direct packed sampling contribute to the savings.

\begin{figure}[t]
    \centering
    \includegraphics[width=\columnwidth]{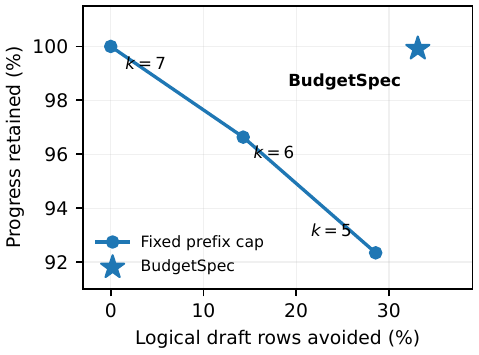}
    \caption{Offline comparison of BudgetSpec's selector and fixed prefix caps. The axes show logical draft rows avoided and estimated conditional token progress retained relative to dense drafting.}
    \label{fig:selector-quality}
\end{figure}

Figure~\ref{fig:selector-quality} compares our selector with fixed prefix caps on the same recorded proposal paths. BudgetSpec avoids 33.12\% of logical draft positions while retaining 99.92\% of the dense baseline's estimated conditional token progress. A fixed cap of five positions avoids 28.57\% of positions but retains only 92.34\% of progress. Increasing the cap to six retains 96.63\% of progress, but reduces the positions avoided to 14.29\%. BudgetSpec avoids more positions and retains more estimated progress than the five- and six-position caps. This offline comparison measures logical draft positions; Table~\ref{tab:sparse-mechanism} reports physical projection rows and token progress measured during serving.

Sparse execution is enabled on 87.7\% of decode steps, and on 94.3\% of steps with $B\geq56$. In the supported sparse CUDA Graphs, vocabulary projection uses 256 rows including padding, compared with 364--448 rows under dense drafting. Four additional sparse graphs require approximately 173 MiB of GPU memory. At $C=32$, the implementation uses dense fallback because the required sparse CUDA Graph configurations are not supported. For fixed $B$ and $P$, the fraction of draft positions skipped by sparse projection, $1-P/(BD)$, increases with $D$, leaving more positions available for pruning with longer draft blocks.

\section{Limitations and Conclusion}
Our sparse drafting reduces vocabulary projection and Markov sampling, but still requires the full parallel drafter backbone. Sparse execution also introduces overhead from position selection and packing, which we address through a cost-based fallback to dense drafting. Our evaluation focuses on a single target-drafter model pair and an A100 GPU with temperature-one sampling.

BudgetSpec uses the verification budget both to schedule target verification and to reduce draft computation. Its graph-aware cost model accounts for CUDA Graph execution tiers when selecting the budget. Sparse drafting then uses the selected budget and current backbone hidden states to select draft prefixes before sampling, reducing vocabulary projection and Markov sampling while preserving the target distribution. We also study compact acceptance predictors and their effects on verification scheduling. At $C=64$, graph-aware cost estimation improves throughput by 5.46\% over the additive model, and sparse drafting adds another 1.62\%. The full BudgetSpec system improves end-to-end throughput by 6.07\% over raw-confidence DSpark and 7.90\% over our reproduced STS baseline.

\bibliographystyle{mlsys2025}
\bibliography{example_paper}

\section*{AI Usage Disclosure}
We used ChatGPT and Claude to a limited extent for literature searches, discussions of experimental design, and language editing. We used Codex mainly for code generation and implementation, with limited use for experimental analysis. The research ideas and initial manuscript draft were our own. We reviewed and verified all AI-assisted work.

\end{document}